\documentclass[10pt, twocolumn, a4paper]{article}

\usepackage[utf8]{inputenc}
\usepackage[T1]{fontenc}
\usepackage[margin=2cm]{geometry}
\usepackage{graphicx}
\usepackage{amsmath, amssymb}
\usepackage{booktabs}
\usepackage[noblocks]{authblk}
\usepackage{lipsum}
\usepackage[authoryear, round]{natbib}
\usepackage{setspace}
\usepackage{fancyhdr}
\usepackage{titlesec}
\usepackage[hidelinks]{hyperref}

\fancypagestyle{titlepage}{
    \fancyhf{}
    \fancyhead[L]{Preprint}
    
    \fancyfoot[C]{\thepage}}

\newcommand{\Pm}{\ensuremath{P_{\mathrm{max}}}}

\titleformat{\section}
  {\normalfont\small\bfseries}
  {\thesection}{1em}{}
\titlespacing*{\section}
  {0pt}{6pt}{3pt}

\title{\textbf{High-phase-angle observations of (3200) Phaethon confirm latitudinal variation in the degree of linear polarisation}}

\author[1]{M. Kolehmainen\thanks{E-mail: meri.kolehmainen@helsinki.fi}}
\author[2]{Z. Gray}
\author[1,3]{M. Granvik}
\author[4,5]{E. MacLennan}
\author[1]{and A. Penttilä}

\affil[1]{Department of Physics, PO Box 64, FI-00014 University of Helsinki, Finland}
\affil[2]{Instituto de Astrofísica de Andalucía (IAA-CSIC), Glorieta de la Astronomía s/n, E-18008 Granada, Spain}
\affil[3]{Asteroid Engineering Laboratory, Lule\r{a} University of Technology, Box 848, SE-98128 Kiruna, Sweden}
\affil[4]{Instituto de Astrofísica de Canarias (IAC), C/Vía Láctea s/n, E-38205, La Laguna, Tenerife, Spain}
\affil[5]{Departamento de Astrofísica, Universidad de La Laguna, C/Astrofísico Francisco Sánchez s/n, E-38200, La Laguna, Tenerife, Spain}

\date{}
\begin{document}

\twocolumn[
  \begin{@twocolumnfalse}
    \maketitle
    \thispagestyle{titlepage}
    \vspace{-1cm}
    \begin{abstract}
      \noindent Several independent measurements of the degree of linear polarisation for the potentially hazardous near-Earth asteroid (3200) Phaethon cluster around 40\% at phase angles $\alpha \sim 100^\circ$ except for a single set of three measurements obtained in 2016 with a polarisation of $\sim50\%$. The higher polarisation has remained unexplained, but is hypothesized to be caused by surface heterogeneity and viewing geometry. We investigate the polarimetric behaviour of Phaethon at large phase angles by presenting new polarimetric R-band observations obtained with the Nordic Optical Telescope during the latest apparition in October 2026, under viewing conditions comparable to the 2016 observations. Our measurements show extremely high polarisation of 49.51\% at phase angle 103.71$^{\circ}$ and exhibit similar polarimetric behaviour as the 2016 measurements, confirming that Phaethon exhibits distinct polarimetric behaviour across apparitions. We find that similar viewing conditions have not been available since 2016 and will not repeat within the next decade. We calculate the distribution of reflected flux across the surface during the observations and find that the flux originates primarily from the northern hemisphere. The cause for the variation in polarimetric behaviour cannot be unambiguously determined, but our results support the hypothesis of latitudinal surface heterogeneity being the most plausible cause.
      \vspace{0.3cm}
      \noindent\textbf{Keywords:} Minor planets, asteroids: individual: (3200) Phaethon -- techniques: polarimetric
      \vspace{0.4cm}
    \end{abstract}
  \end{@twocolumnfalse}
]

\section{Introduction}
Polarimetric observations of potentially hazardous asteroid (3200) Phaethon show differences on the order of 10 percentage points in the degree of linear polarisation, notably only seen at large phase angles. First observed by \citet{2018ITO} during the 2016 apparition, Phaethon exhibited extremely high polarisation up to 50\% at phase angle $\alpha = 106.5^{\circ}$, while follow-up observations during the 2017 and 2021 apparitions \citep{2018SHINNAKA, 2018DEVOGELE, 2020OKAZAKI, 2022KISELEV, 2022GEEM} report lower polarisation, only up to 40\% at comparable phase angles. \citet{Gray-2026-Phaeton} report values obtained during the 2019 apparition between the previous groups. We will hereafter refer to these, respectively, as high-, low- and mid-{\Pm} polarimetric behaviours. While Phaethon has been observed multiple times within the past decade, no observations have shown the same polarimetric behaviour as those reported by \citet{2018ITO}.

Polarimetry is a valuable technique for inferring the surface properties of airless solar system objects. It is particularly sensitive to regolith properties, such as grain size and composition \citep{2024BAGNULO}, and thus, surface heterogeneity is hypothesized to be one of the potential causes behind the differences in polarimetric phase curves \citep{Gray-2026-Phaeton}. Previous studies of Phaethon using diverse techniques, including spectroscopic observations \citep{2018KARETA, 2019LAZZARIN, 2019LEE, 2020OHTSUKA,2022KISELEV, 2024BETZLER, 2025ANGRISANI}, radar observations \citep{2019TAYLOR}, geophysical modelling \citep{2025JO} and thermal inertia modelling \citep{2022MACLENNAN}, also suggest that the asteroid could have surface heterogeneity. 

Phaethon is in many ways an unusual object, in addition to its polarimetric behaviour. Despite being classified as an asteroid, comet-like activity has been observed during its perihelion passages \citep{2013LIJEWITT}, the object has been dynamically linked to the Geminid meteor shower \citep{1983WHIPPLE} and there are indications of a possible link with near-Earth asteroid (155140) 2005 UD \citep{2006OHTSUKA, 2006JEWITT}, suggesting a common origin potentially produced by past disruption events. Phaethon is also the target of the upcoming JAXA DESTINY\textsuperscript{+} mission \citep{2020OKAZAKI}. As the launch nears, the astronomical community has only one apparition left to gather information on Phaethon before the mission.

Here, we present polarimetric observations obtained in October 2026 with a similar viewing geometry as the previous high-{\Pm} measurements \citep{2018ITO}. We also calculate the distribution of reflected flux across the surface to determine which regions of the surface our observations sample and compare the viewing conditions during the past decade and the forthcoming decade.

\section{Observations and Analysis}

We obtained imaging polarimetric observations of Phaethon on two dates; 1st and 6th October 2026 at phase angles $\alpha = 103.71^\circ$ and $\alpha = 80.97^\circ$, respectively. The measurements were obtained at the largest possible phase angles as the differences in the polarimetric phase curve are the most pronounced near \Pm. On both nights, Phaethon was briefly visible for only $\sim$2 hours after sunset, allowing for a short nightly observation period. We did not study rotational variability of polarisation due to the constrains from the short observing window. Observations were conducted under clear skies with seeing <1.0" and $\sim$1.0" on the first and second night, respectively. The observations were done with the 2.5\,m Nordic Optical Telescope in La Palma, Canary Islands, as a part of the NEOPOLAST (NOT NEO polarimetry and astrometry for planetary defense) observational campaign. Observations were done in R-band (Filter \#76, R\_Bes 650\_130) with the Alhambra Faint Object Spectrograph and Camera (ALFOSC) instrument. 

The observing strategy and data reduction techniques follow those described in detail in \citet{Gray-2026-Phaeton}. The observing sequence includes a series of exposures with a $\lambda/2$ retarder waveplate rotated to 16 position angles (0$^\circ$, 22.5$^\circ$, ..., 337.5$^\circ$) and individual exposure times of 75\,s and 60\,s on the first and second night, respectively. 

The data is reduced using standard beam swapping technique \citep{2009BAGNULO} to derive the reduces Stokes parameters $P_Q = P/I$ and $P_U = U/I$. Additionally, we compute Null Stokes parameters $N_Q$ and $N_U$, and polarisation angle relative to the normal of the scattering plane $\theta = 0.5 \arctan(P_U/P_Q)$. These values are used as quality checks to determine the accuracy of the Stokes parameter measurements. For a measurement to not be rejected we expect the Null parameters to be zero within uncertainty and the polarisation angle to be aligned with the normal of the scattering plane when polarisation is positive. In addition, the quality of measured values are assessed using aperture polarimetry, measuring all polarisation parameters for aperture sizes between 1--30 pixels with 1 pixel increments. Here, the resulting growth curves from both nights are exceptionally stable across aperture sizes, indicating the measured values are independent of aperture size.

Following \citet{Gray-2026-Phaeton}, we also calculated the viewing geometry and surface flux distributions for each of our observing epochs. For consistency we use the same shape model, consisting of 730 vertices and 1456 triangular facets constructed from radar, lightcurve, and occultation observations \citep{marshall_acm2026}. For each observation, the incident and emergent angles for the shape model facets are computed from the spin pole ($\lambda_{\mathrm{eclip}} = 318.1^{\circ}$, $\beta_{\mathrm{eclip}} = -52.5^{\circ}$) and with ecliptic coordinates of Phaethon relative to the observer and the Sun. The incident and emergent angles are then used to compute the relative amount of reflected sunlight according to the Lommel-Seeliger scattering function \citep{lumme1981}. The rotationally-averaged distribution of reflected sunlight per facet tilt is computed and relative contributions are grouped by facet tilt, which is defined as the orientation of the facet relative to the direction perpendicular to the spin pole. Facet tilt broadly correlates with geographic latitude, with positive and negative facet tilts approximately corresponding to the northern and southern surface regions.

\section{Results}
\begin{figure}
    \includegraphics[width=\columnwidth]{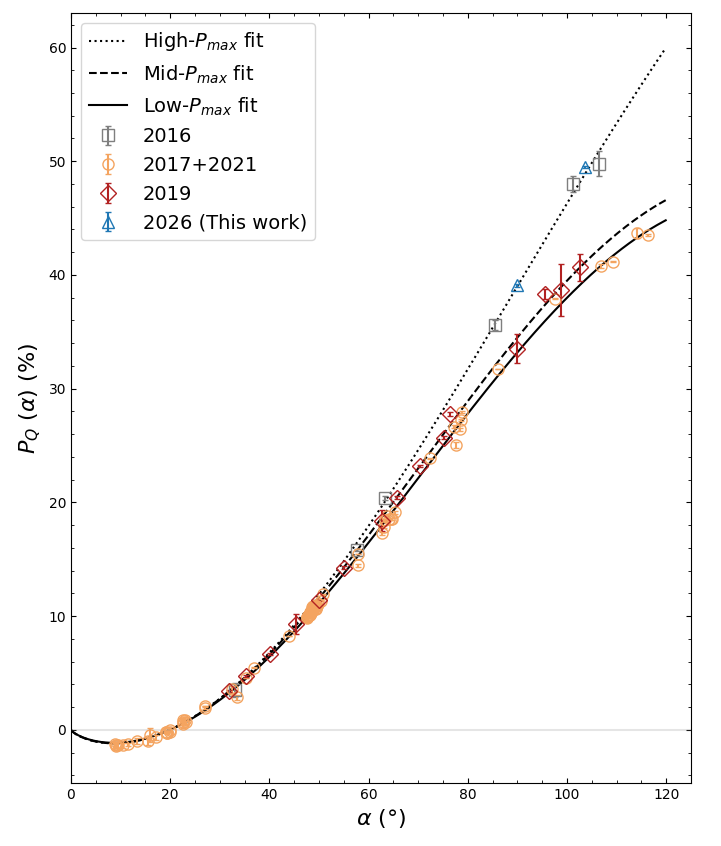}
    \caption{Polarimetric observations of Phaethon. The trigonometric model fits, Eq. \ref{eq:trigonometric}, are grouped as follows; low-{\Pm} \citep{2018SHINNAKA, 2018DEVOGELE, 2020OKAZAKI, 2022KISELEV, 2022GEEM}, mid-{\Pm} \citep{Gray-2026-Phaeton}, high-{\Pm} \citep[this work]{2018ITO}.}
    \label{fig:phase}
\end{figure}

We measure extremely high polarisation with $P_Q = 49.51\pm0.11\%$ at $\alpha = 103.71^{\circ}$ and $P_Q = 39.08\pm0.14\%$ at $\alpha = 89.97^{\circ}$. Our measurements are reported in Table~\ref{table:1} and plotted as a function of phase angle in Fig.~\ref{fig:phase}, along with R-band measurements from previous apparitions for comparison.

\begin{table*}
    \centering
    \caption{Nightly average aperture polarimetry measurements of Phaethon. \textsuperscript{a} Mid-observation UT-time, \textsuperscript{b}phase angle, \textsuperscript{c,d} reduced Stokes parameters, \textsuperscript{e,f} Null Stokes parameters, \textsuperscript{g} polarisation angle.}      
    \label{table:1}         
    \begin{tabular}{l c c c c c c c c}
        \hline
        Date & \textsuperscript{a}UT-time & Exptime & \textsuperscript{b}$\alpha (^\circ)$ & \textsuperscript{c}$P_Q(\%)$ & \textsuperscript{d}$P_U(\%)$ & \textsuperscript{e}$N_Q$ & \textsuperscript{f}$N_U$ & \textsuperscript{g}$\theta (^\circ)$\\
        \hline          
        2026-Oct-1 & 20:10 & 14x75 s & 103.71 & $49.51\pm0.11$ & $0.01\pm0.12$ & -0.0083 & 0.0038 & $0.0067\pm0.07$\\ 
        2026-Oct-6 & 19:48 & 8x60 s & 89.97  & $39.08\pm0.14$ & $-0.15\pm0.15$ & -0.27 & 0.15 & $179.89\pm0.11$\\
        \hline  
    \end{tabular}
\end{table*}

The new polarisation measurements follow the trend shown in \cite{2018ITO} with a clearly higher {\Pm} behaviour as compared to mid- and low-{\Pm} observations from 2019 and from 2017 and 2021, respectively. We calculate the polarimetric phase curves of the three groups using the trigonometric model \citep{1993LUMME, 2005PENTTILA}:
\begin{equation}
    P(\alpha) = b \sin^{c_1}(\alpha) \cos^{c_2}(\alpha/2) \sin(\alpha-\alpha_0), \label{eq:trigonometric}
\end{equation}
which is fitted with parameters $\alpha_0,b,c_1,c_2$ partly shared and partly separated between the data groups. $\alpha_0$ and $c_1$ are constant across all data groups while values of $b$ and $c_2$ vary. The best-fit curve values are shown in Table~\ref{table:fits}. Following \citet{Gray-2026-Phaeton}, we group together the 2017 and 2021 datasets into the low-{\Pm} group, 2019 into the mid-{\Pm}, and this time, 2016 and 2026 into the high-{\Pm} group. The high-{\Pm} best-fit parameters are consistent, within uncertainty, with parameters computed for only the \citet{2018ITO} measurements in \citet{Gray-2026-Phaeton} (Appendix B), and thus we conclude that the measurements from 2016 and our new measurements exhibit the same polarimetric behaviour.

\begin{table*}
    \centering
    \caption{Best-fit parameters of the trigonometric polarisation phase curve, Eq. \ref{eq:trigonometric}, fit for low-, mid-, and high-{\Pm}.}
    \label{table:fits}
    \begin{tabular}{l c c c c c}
        \hline
        Data group & $\alpha_0(^\circ)$ & $b$ & $c_1$ & $c_2$ & Datasets \\
        \hline
        High-\Pm & $19.97\pm0.36$ & $25.34\pm0.51$ & $0.760\pm0.031$ & $-1.424\pm0.045$ & 2016+2026\\
        Mid-\Pm  & $19.97\pm0.36$ & $25.53\pm0.29$ & $0.760\pm0.031$ & $-1.048\pm0.022$ & 2019\\
        Low-\Pm  & $19.97\pm0.36$ & $24.56\pm0.26$ & $0.760\pm0.031$ & $-1.048\pm0.022$ & 2017+2021\\
        \hline
    \end{tabular}
\end{table*}

\begin{figure*}[!h]
    \centering
    \includegraphics[width=0.9\hsize]{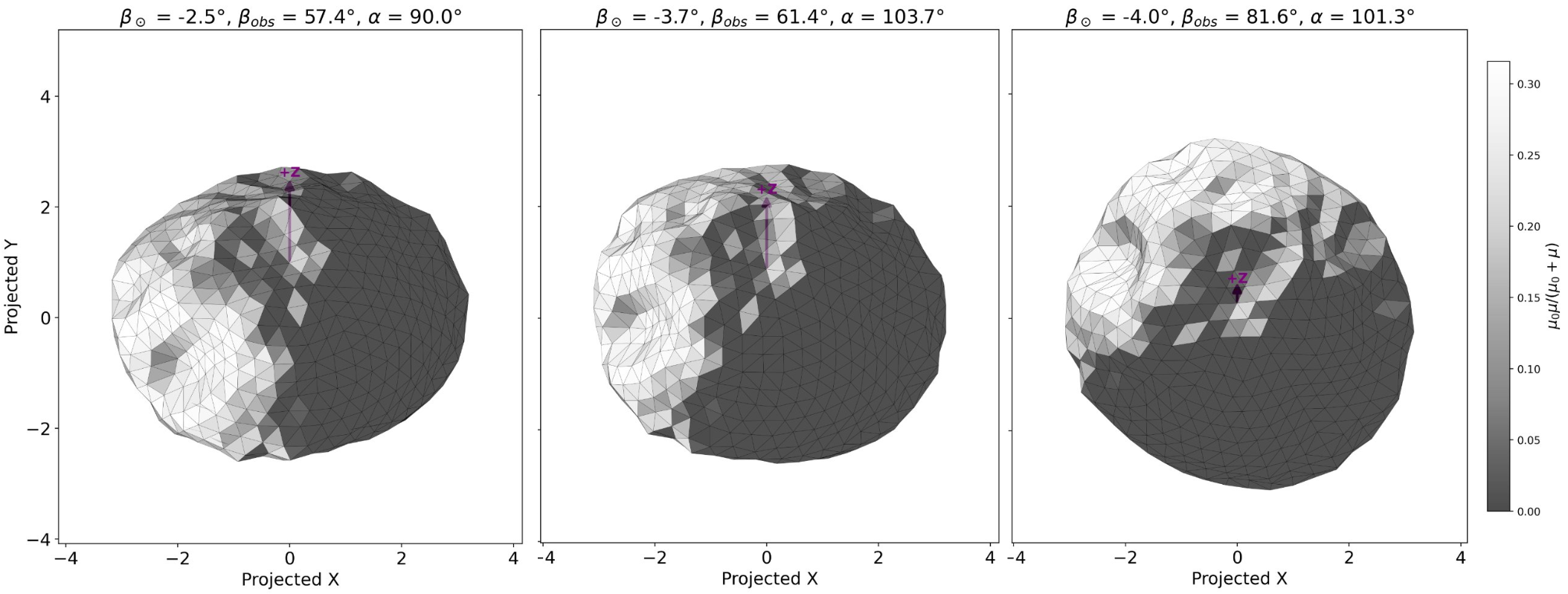}
    \caption{Rendered viewing geometry of Phaethon for our 2026 October 01 (left panel) October 06 (middle panel) observations. The geometry of polarimetric measurement on 2016 Sep 16 from Ito et al. 2018 (right panel) is shown for reference. See text and \citet{Gray-2026-Phaeton} for further details.}
    \label{fig:geometry}
\end{figure*}

\begin{figure}[t]
    \includegraphics[width=0.8\columnwidth]{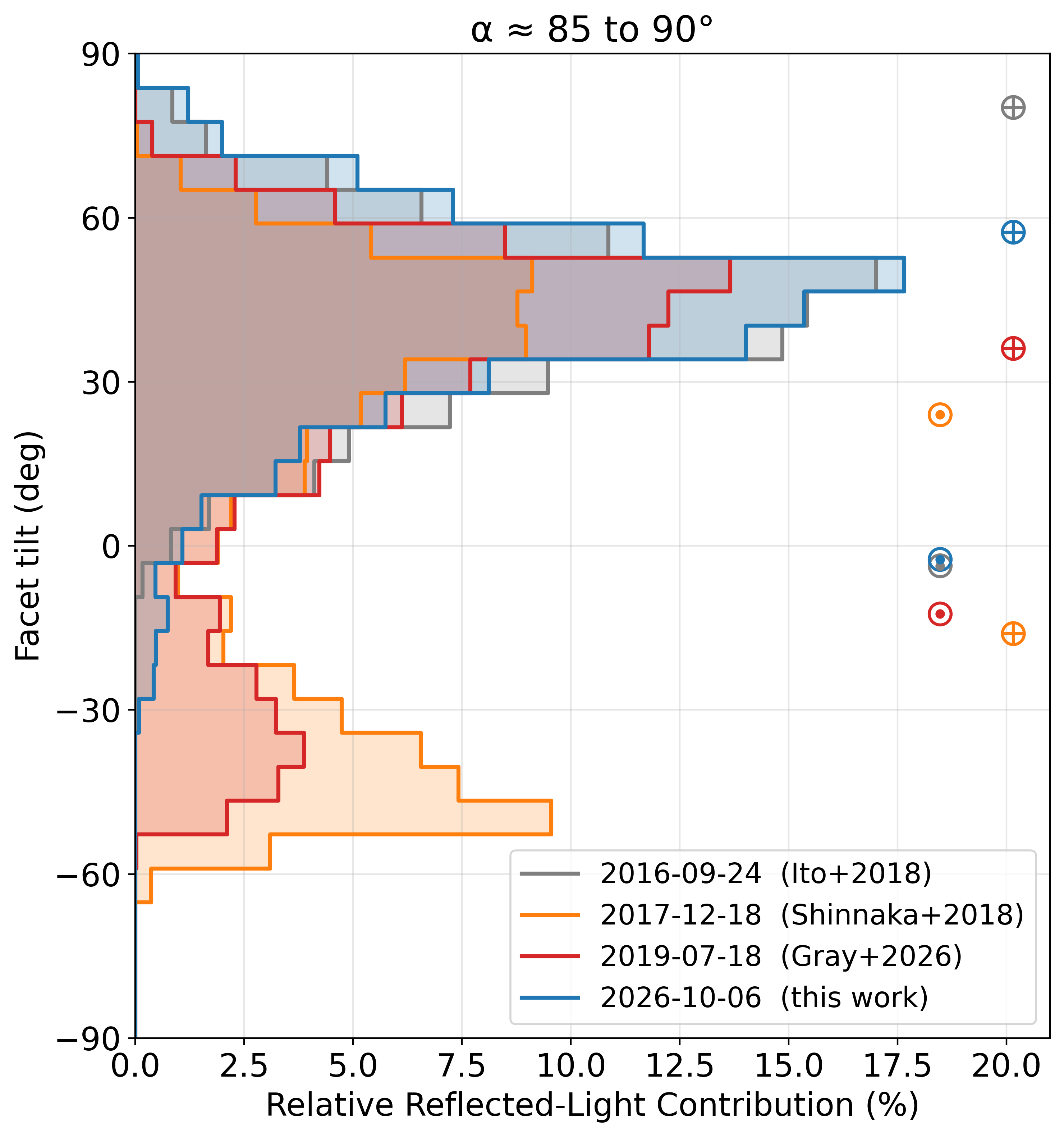}
    \includegraphics[width=0.8\columnwidth]{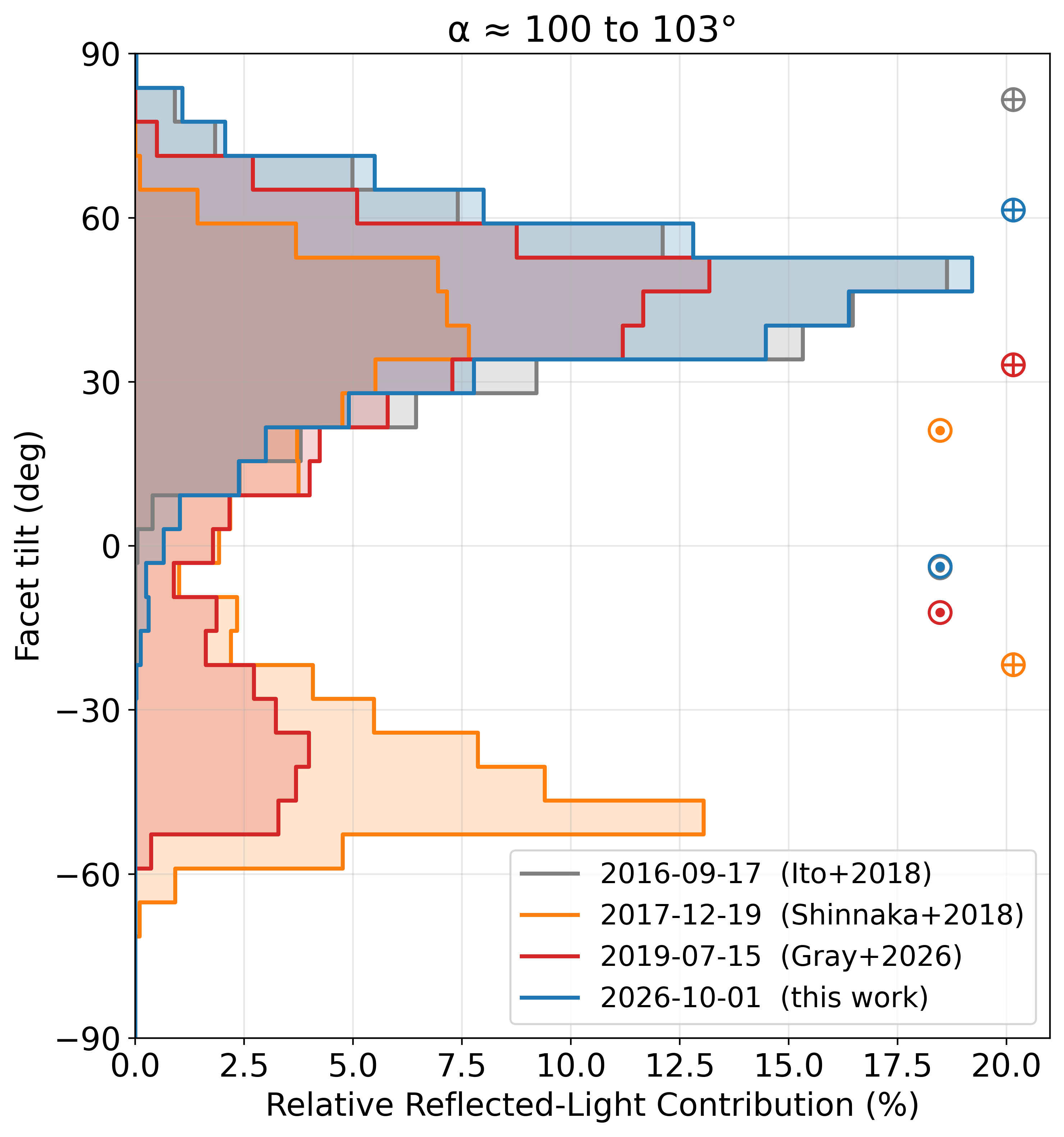}
    \caption{Reflected light distributions rotationally-averaged and binned by facet tilt for the apparitions considered herein. The sub-solar and sub-observer latitudes are denoted by the symbols $\odot$ and $\oplus$, respectively. Their numerical values, as well percentage of flux originating from positive- and negative-tilt facets are listed in Table~\ref{tab:subsunobs}. See text and \citet{Gray-2026-Phaeton} for more details.}
    \label{fig:lat_vis}
\end{figure}

Rendered viewing geometries of Phaethon are shown in Fig.~\ref{fig:geometry} for both of our observing epochs, as well as one comparable observing epoch of \citet{2018ITO} at $\alpha \sim 100^{\circ}$. We also compare the surface flux distributions of our measurements to those of previous observations at phase angles $85^{\circ}\lesssim\alpha\lesssim90^{\circ}$ and $100^{\circ}\lesssim\alpha\lesssim103^{\circ}$ in Fig.~\ref{fig:lat_vis}. The sub-solar and sub-observer latitudes alongside flux contributions from each hemisphere are given in Table~\ref{tab:subsunobs}.

\begin{table} 
    \centering
    \caption{$^{\rm{a}}$Phase angle; $^{\rm{b}}$sub-solar latitude; $^{\rm{c}}$sub-observer latitude; $^{\rm{d}}$percentage of flux originating from northern hemisphere; and $^{\rm{e}}$percentage of flux originating from southern hemisphere (the remainder originates from the equator) for epochs included in Figure~\ref{fig:lat_vis}.}
    \label{tab:subsunobs}
    \begin{tabular}{llcccc}
        \hline
        $^{\rm{a}}\alpha$($^{\circ}$) & Epoch & $^{\rm{b}}\beta_{\odot} (^{\circ})$ & $^{\rm{c}}\beta_{\oplus} (^{\circ})$ & $^{\rm{d}}$N(\%) & $^{\rm{e}}$S(\%) \\
        \hline
        85--90 & 2016-Sep-24 $^1$ & -2 & 83 & 99 & <1 \\
               & 2017-Dec-18 $^2$ & 21 & -14 & 57 & 40 \\
               & 2019-Jul-18 $^3$ & -10 & 33 & 78 & 20 \\
               & 2026-Oct-06 $^4$ & -2 & 57 & 97 & 2 \\
        \hline
        100--103 & 2016-Sep-17 $^1$ & -4 & 82 & >99 & <1 \\
                 & 2017-Dec-19 $^2$ & 21 & -22 & 47 & 51 \\
                 & 2019-Jul-15 $^3$ & -12 & 33 & 78 & 20 \\
                 & 2026-Oct-01 $^4$ & -4 & 61 & 99 & <1 \\
        \hline
        \multicolumn{6}{p{\columnwidth}}{\footnotesize $^1$\citet{2018ITO}; $^2$\citet{2018SHINNAKA}; $^3$\citet{Gray-2026-Phaeton};$^4$This work}
    \end{tabular}
\end{table}

These analyses show that our measurements and those of \citet{2018ITO} have similar viewing geometries. Both observations sample primarily the northern hemisphere with 97\% and 99\% of flux coming from the northern hemisphere during our first and second epoch, respectively, and $\sim99\%$ during \citet{2018ITO}'s observations. \citet{2018SHINNAKA} sampled significantly more of the southern hemisphere with only $\sim50\%$ of flux coming from the north, and \citet{Gray-2026-Phaeton} sampled both hemispheres, with a 78\% contribution from the northern hemisphere.

\section{Discussion}

Our observations show the same extremely high polarisation as measured by \citet{2018ITO} in 2016, and thus, verify that Phaethon exhibits distinct polarimetric behaviour across different apparitions.

\citet{Gray-2026-Phaeton} explore possible interpretations for the reported differences in polarisation, including perihelion-related activity, viewing geometry, and surface heterogeneity. Their results suggest latitudinal heterogeneity of regolith properties to be the leading explanation, in particular related to a difference in particle grain size between the northern (coarser grains) and southern (finer grains) as proposed by \citet{2022MACLENNAN}. Another possible contributing factor is viewing geometry and surface topography. High-{\Pm} observations by \citet{2018ITO} were obtained with less extreme incidence- and emergence angles than mid- and low-{\Pm} measurements, resulting in different shadowing and masking effects and, potentially, differences in the polarimetric response.

Our analysis shows similar flux distributions between our observations and the high-{\Pm\ observations of \citet{2018ITO}, while low- and mid-{\Pm\ large phase angle observations have a much higher flux contribution ($>20\%$) from the southern hemisphere, indicating there to be hemispherical differences in the polarimetric response. Thus, our results support the hypotheses of \citet{Gray-2026-Phaeton}, showing strong evidence for Phaethon exhibiting latitudinal heterogeneity. In a related study, light scattering regolith modelling by \citet{2026VUORI} suggest that the different polarimetric responses could be caused by differences in the contribution of small troilite particles relative to larger olivine-hosted particles in the regolith. They do not conclude, however, whether this is due to shadowing effects from local topography changes or latitudinal heterogeneity in the surface regolith. If intrinsic surface heterogeneity does indeed exist, they predict there to be a 20\% relative albedo difference between the hemispheres due to troilite abundance. 

To provide a broader perspective on the observing conditions across different apparitions, we compute phase angle alongside sub-solar and sub-Earth latitudes as a function of time (Figure~\ref{fig:timeline}). The sub-observer latitude is high during the \citet{2018ITO} observations and our observations, but remains smaller during all other observations. In particular, the 2026 apparition is the first time since 2016 that similar observing conditions are available, allowing us to sample primarily the northern hemisphere ($\beta_{\oplus} \gtrsim 57^{\circ}$) at large phase angles ($\alpha \gtrsim 85^{\circ}$). Therefore, if the latitudinal surface heterogeneity driven polarisation variation hypothesis \citep{Gray-2026-Phaeton} is correct, this explains why such high polarisation has not been observed until now. Notably, similar observing conditions will not be available again during the next decade. In late 2029 the sub-Earth latitude will be larger, but not when the highest phase angles are observable. The DESTINY\textsuperscript{+} fly-by is planned for November 2030, during which the sub-solar latitude of Phaethon will be $\sim20^{\circ}$ according to our analysis, making both hemispheres simultaneously illuminated and differences between them observable.

\begin{figure*}[t]
    \centering
    \includegraphics[width=0.85\hsize]{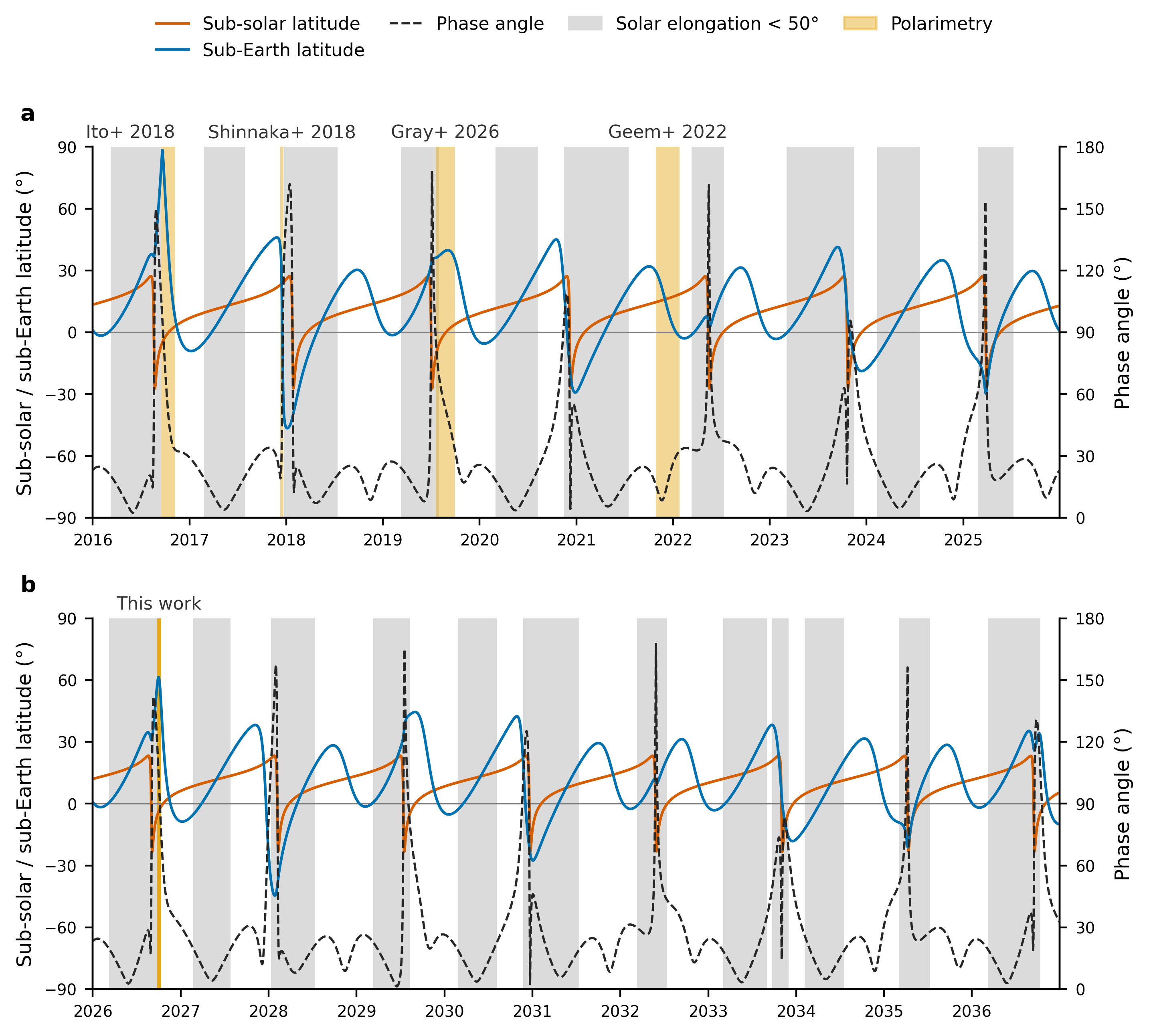}
    \caption{Phaethon viewing geometry; sub-solar latitude, sub-Earth latitude and phase angle, between 2016 and 2036. 2016-2025 in panel (a) and 2026-2036 in panel (b). See text for further details.}
    \label{fig:timeline}
\end{figure*}

These new results could have direct implications for the DESTINY\textsuperscript{+} mission visiting Phaethon in a few years as evidence of hemispherical heterogeneity piles up. As DESTINY\textsuperscript{+} is observing Phaethon in a spatially-resolved manner, the hypothesized surface heterogeneity may further be quantified.

\section{Conclusions}

By conducting imaging polarimetric observations of (3200) Phaethon during the October 2026 apparition we measured extremely high polarisation, previously measured only by \citet{2018ITO}. We sample primarily only the northern hemisphere of the asteroid. We confirm Phaethon to exhibit significantly different polarimetric behaviours across measurements from different apparitions. The cause is not unambiguous due to the disk-integrated nature of the measurements, but our results support the interpretations presented in \citet{Gray-2026-Phaeton} with surface heterogeneity arising as the most likely cause and viewing geometry potentially also contributing. We eagerly await DESTINY\textsuperscript{+} measurements, which could be used to study the surface in more detail.

\section*{Acknowledgements}

Based on observations made with the Nordic Optical Telescope, owned in collaboration by the University of Turku and Aarhus University, and operated jointly by Aarhus University, the University of Turku and the University of Oslo, representing Denmark, Finland and Norway, the University of Iceland and Stockholm University at the Observatorio del Roque de los Muchachos, La Palma, Spain, of the Instituto de Astrofisica de Canarias. The NOT data were obtained under program ID P74-803 (PI Granvik). The new data presented here were obtained with ALFOSC, which is provided by the Instituto de Astrofisica de Andalucia (IAA) under a joint agreement with the University of Copenhagen and NOT. Financial support to cover observations and data reductions obtained from ESA S2P via 6ROADS through the CARMEN project. M.G. is partially supported by the Research Council of Finland (\#361233) and the Swedish Research Council (\#2022-04615).

\renewcommand{\bibfont}{\small}
\setlength{\bibsep}{0pt}
\setlength{\bibhang}{0.5em}
\providecommand{\doi}[1]{}
\renewcommand{\doi}[1]{}
\renewcommand{\url}[1]{}
\bibliographystyle{abbrvnat}
\bibliography{sources}

\end{document}